\documentclass[lettersize,journal]{IEEEtran}
\usepackage{amsmath,amsfonts}
\usepackage{algorithmic}
\usepackage{algorithm}
\usepackage{array, booktabs, makecell, multirow}
\usepackage[caption=false,font=normalsize,labelfont=sf,textfont=sf]{subfig}
\usepackage{enumitem}
\usepackage{textcomp}
\usepackage{stfloats}
\usepackage{url}
\usepackage{verbatim}
\usepackage{graphicx}
\usepackage{cite}
\usepackage{xcolor}

\begin{document}



\title{With Secret Steps, Thou Walkest: Privacy-Aware Continual Gait Recognition with Task-Specific Modulation and Wavelet Replay}

\author{Mattia Tamiazzo, Tommaso Danieli, and Simone Milani
\thanks{M. Tamiazzo, T. Danieli, and S. Milani are with the Department of Information Engineering, University of Padova, Padova, Italy.}
\thanks{Corresponding author: Mattia Tamiazzo (e-mail: mattia.tamiazzo.1@phd.unipd.it). E-mail addresses:  tommaso.danieli.1@studenti.unipd.it (T. Danieli), simone.milani@dei.unipd.it (S. Milani).}}



\maketitle

\begin{abstract}


Continual learning allows biometric identification systems to enroll new subjects without full retraining, but sequential fine-tuning causes catastrophic forgetting.
Moreover, the shared parameters that retain old knowledge also expose information about the training samples to membership inference attacks (MIA). 
Code Division Modulation Layers (CDML) conceal task embeddings behind secret pseudo-random sequences reducing MIA success, but the limits introduced by a shared backbone decrease accuracy unless replay is used. 
This paper proposes a task-specific adapt-and-modulate strategy for continual gait identification: after the first task the backbone is frozen, each task trains only a Low-Rank Adaptation (LoRA) adapter pair, and a CDML layer modulates the embedding with a per-task secret; Wavelet Generative Replay (WGR) can further replace stored samples with synthetic ones. 
We evaluate the proposed configurations against replay, regularization, and MIA-defense baselines on three IMU gait datasets (whuGAIT, UCI-HAR, WISDM) with a convolutional and a selective state-space backbone (FB-Mamba), under six inference attacks.
With the correct task configuration, adding adapters to CDML improves final mean identification accuracy by 20.5 to 51.5 percentage points across the six dataset--backbone combinations. Moreover, under four different adversarial scenarios with increasing levels of access, membership inference performance remains close to chance when the attacker lacks the task-specific components or possesses those of another task. In contrast, conventional CL adapters and replay-based strategies mitigate forgetting but, without CDML, exhibit greater information leakage.

\end{abstract}


\section{Introduction}

Continual Learning (CL) has recently attracted increasing interest in biometric identification systems, where different subjects and acquisition conditions are progressively introduced over time. 
By updating a pre-trained model without requiring complete retraining, CL can substantially reduce the computational cost of maintaining biometric recognition systems~\cite{zhao2021continual}. 
However, learning new identities sequentially introduces two major challenges: retaining knowledge acquired from previous tasks and protecting the privacy of enrolled subjects.

A central limitation of sequential fine-tuning is catastrophic forgetting, i.e., the recognition performance on previously learned identities progressively deteriorates as new tasks are introduced. 
Several approaches have been proposed to mitigate this issue, including replay-based methods~\cite{rebuffi2017icarl,buzzega2020der,park2025survey}, regularization strategies~\cite{kirkpatrick2017ewc,li2017lwf}, and knowledge distillation~\cite{camuffo2023continual}. 
Nevertheless, these strategies may require the storage of representative training samples, the maintenance of an additional model state, or the introduction of constraints into the optimization process.

\begin{figure}[t]
    \centering
    \includegraphics[width=0.9\linewidth]{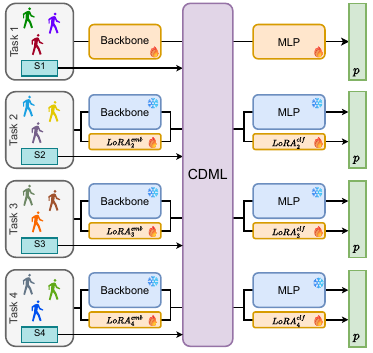}
    \caption{Overview of the proposed CDML+LoRA framework across sequential tasks. The shared backbone and classifier are trained on Task 1, and then frozen from Task 2 onward. Each subsequent task trains only its lightweight, task-specific LoRA adapters, while a CDML layer modulates the resulting embedding using the corresponding sequence $s_k$ before classification.}
    \label{fig:graphical_abstract}
\end{figure}

In addition to knowledge retention, privacy is a fundamental concern in biometric CL. 
Since model parameters and learned representations can retain information about previously observed biometric samples, an adversary may exploit a trained model to infer sensitive information about its training data. 
In particular, Membership Inference Attacks (MIAs) aim to determine whether a given sample was used during training~\cite{shokri2017mia,yeom2018privacy,carlini2022mia,niu2024survey}. 

Recently, the work in~\cite{milani2026cdml} addressed the trade-off between knowledge retention and privacy preservation by introducing a Code Division Modulation Layer (CDML). 
CDML scrambles task embeddings using orthogonal pseudo-random sequences, whose seeds are shared only with authorized terminals. 
This mechanism reduces membership inference performance to chance level while requiring only a 4-byte seed per task, achieving recognition performance comparable to replay-based approaches. 
However, CDML provides limited plasticity when adapting to new tasks, making additional mechanisms necessary to improve the representation of newly enrolled identities.

In this work, we extend the CDML framework along two complementary directions. First, we introduce a parameter-efficient adaptation strategy based on Low-Rank Adaptation (LoRA)~\cite{hu2021lora}, which enables task-specific updates to both the embedding representation and classification boundaries without modifying the shared pretrained parameters. 
Second, we propose Wavelet Generative Replay (WGR), a pseudo-rehearsal mechanism that synthesizes representative training samples from compact statistical summaries of wavelet coefficients. 
By storing statistics rather than raw biometric windows, WGR provides a replay mechanism with reduced data storage requirements and avoids retaining original biometric samples. 
The generated samples can be combined with CDML modulation, preserving the task-specific privacy mechanism during rehearsal. Indeed, the introduction of a modulating code enables conditional protection under secret-component access restrictions and broadens the spectrum of the feature representation while increasing the encoding capacity.
As illustrated in Fig.~\ref{fig:graphical_abstract}, we introduce task-specific LoRA adapters in both the embedding and classification layers. 
After the initial training task, the shared backbone and classifier are frozen, and subsequent tasks update only their corresponding lightweight adapters. 
This design enables task-specific adaptation while avoiding modifications to the shared pretrained parameters.
Finally, we replace the 32-bit seeds of~\cite{milani2026cdml} with independent 128-bit keys and define an explicit threat model with four adversaries of increasing capability.
The code to reproduce our experiments is publicly available.\footnote{\url{https://github.com/tazoo-code/cdml-lora}}

The main contributions of this work are summarized as follows:
\begin{itemize}
    \item We introduce an adapt-and-modulate strategy combining task-specific Low-Rank Adaptation and Code Division Modulation Layer for continual gait identification, enabling task-specific adaptation while preserving the privacy mechanism of CDML.

    \item We propose Wavelet Generative Replay (WGR), a pseudo-rehearsal mechanism that synthesizes representative biometric windows, mitigating catastrophic forgetting without storing raw samples.

    \item We investigate different configurations combining LoRA, WGR, and CDML, analyzing their respective contributions to plasticity, knowledge retention, and privacy.

    \item We conduct an extensive evaluation across two backbone architectures and three gait identification datasets, assessing recognition performance, catastrophic forgetting, and privacy leakage against membership attacks under different adversarial scenarios.
\end{itemize}

\section{Related Work}
\label{sec:related}

Continual learning addresses the problem of acquiring new knowledge from new data while retaining previously learned information. 
In biometric identification, the enrollment of new subjects requires the recognition model to accommodate additional identities without complete retraining. 

Existing approaches to catastrophic forgetting can be grouped into replay-based, regularization-based, and distillation-based methods. 
Replay-based approaches mitigate forgetting by reintroducing information from previously learned tasks during training. 
A straightforward strategy is to retain a subset of previous training samples and combine them with the data of the current task. 
For instance, iCaRL~\cite{rebuffi2017icarl} maintains a limited exemplar memory, selecting representative samples to approximate the distributions of previously observed classes. 
Other approaches, such as Dark Experience Replay (DER) and its extension DER++~\cite{buzzega2020der}, retain previous model outputs alongside selected training samples and use them as additional supervision when learning subsequent tasks. 
Although replay-based methods can effectively preserve previously acquired knowledge, their reliance on stored samples or associated information may introduce privacy and data-management concerns, particularly in biometric applications.

Regularization-based methods instead constrain parameter updates to reduce their interference with previously learned tasks.
Elastic Weight Consolidation (EWC)~\cite{kirkpatrick2017ewc}, for example, estimates the importance of model parameters using the Fisher information matrix and penalizes changes to parameters considered important for previous tasks. 
Learning without Forgetting (LwF)~\cite{li2017lwf} uses knowledge distillation to preserve the predictions of the previous model on data from the current task. 
More generally, distillation-based approaches preserve previous knowledge by constraining the outputs or intermediate representations of the updated model to remain consistent with those of an earlier model~\cite{camuffo2023continual}. 
Finally, optimization-based methods explicitly modify gradient updates to reduce interference between tasks. 
Gradient Episodic Memory (GEM)~\cite{lopez2017gradient}, for instance, constrains updates so that they do not increase the loss on stored examples from previous tasks. 
These approaches offer different trade-offs between memory requirements, computational complexity, and the ability to retain previously learned information.

A complementary direction focuses on improving the adaptability of neural networks through task-specific parameters. 
Feature modulation approaches, such as FiLM~\cite{perez2018film}, condition intermediate network activations on learned parameters, enabling task-dependent transformations without requiring independent models. 
More recently, parameter-efficient fine-tuning methods have gained attention as a means of adapting pretrained networks while limiting the number of trainable parameters. 
In particular, Low-Rank Adaptation (LoRA)~\cite{hu2021lora} represents parameter updates through low-rank matrices, reducing the number of parameters that must be optimized and stored. 
Extensions have explored its use in online and continual adaptation settings~\cite{wei2025online,bhat2026parameter}. 
In continual learning, task-specific adapters can provide additional flexibility when learning new tasks while keeping the shared backbone fixed. 
However, parameter-efficient adaptation alone does not ensure that information acquired from previous tasks is retained, nor does it directly address the privacy of task-specific parameters.
Continual learning has also been studied on wearable and mobile sensor data,
with a benchmark of existing techniques for human activity
recognition~\cite{jha2021continual} and an analysis of self-supervised
representation learning with incremental data~\cite{liu2023selfsupervised}.

An alternative to retaining real training samples is pseudo-rehearsal, in which synthetic samples are generated from a compact representation of previously observed data. 
Such approaches aim to preserve information from earlier tasks while reducing the need to store the original training samples~\cite{zhu2021prototype,delange2021continual}. 
Their effectiveness depends on the ability of the generative mechanism to capture relevant properties of the original data. 
In biometric applications, this provides a useful trade-off between the retention of raw samples and the loss of previously acquired knowledge.


Deep biometric models can encode sensitive information in both their parameters and intermediate representations.
Consequently, even when raw biometric samples are not directly accessible, an adversary may infer information about the individuals represented in the training data.

Membership Inference Attacks (MIAs) investigate whether a particular sample was included in the training set of a target model. 
Early approaches exploit differences in the model's prediction confidence between training and non-training samples~\cite{shokri2017mia,yeom2018privacy}. 
Subsequent work has introduced more sophisticated attacks based on output distributions, including likelihood-ratio approaches that use shadow models to estimate the behavior of the target model under the member and non-member hypotheses~\cite{carlini2022mia}. 
Recent surveys have further investigated the effectiveness and limitations of these attacks across different learning settings~\cite{niu2024survey}.

Several defenses have been proposed to reduce membership leakage.
Differentially private training~\cite{abadi2016dpsgd} bounds the influence of each training sample at the cost of a substantial accuracy loss, while adversarial regularization~\cite{nasr2018advreg}, self-distillation~\cite{tang2022selena}, and RelaxLoss~\cite{chen2022relaxloss} reduce the gap between the model's behavior on training and unseen samples; MemGuard~\cite{jia2019memguard} instead perturbs the output scores at inference time.
These defenses act on what a fully informed adversary can extract from the model.

In continual biometric identification, these threats become particularly relevant because the model is progressively exposed to different groups of subjects. 
Information learned from previous tasks may persist in shared parameters and representations, potentially allowing an adversary to exploit the model after subsequent updates. 
Moreover, task-specific components introduced to facilitate adaptation may expose additional information about the enrolled subjects. 
This motivates evaluating privacy leakage throughout the continual learning process and under different assumptions about the information available to an adversary.
\section{Method}
\label{sec:method}

In this section, we present the core architecture of the \emph{adapt-and-modulate} strategy. 
The main idea is to perform task adaptation using Low-Rank Adaptation (LoRA), followed by a feature modulation carried out using a pseudo-random sequence~\cite{milani2026cdml}.
The following paragraphs describe how these mechanisms mitigate performance degradation and privacy leakage.  

\subsection{Backbone Architectures}
\label{ssec:backbone}

The primary model employed for gait identification is the CNN introduced in~\cite{zou2020gaitcnn} (here identified as \textit{GaitCNN}). 
The network is composed of four 1D convolutional blocks (convolution, ReLU activation, and max-pooling layers), followed by a flattening layer that projects the feature vector into an $n$-dimensional embedding.
The latent representation is passed to a Multilayer Perceptron (MLP) classification layer with softmax activation, producing the final identification probabilities.

As an alternative architecture, we evaluate a Forward-Backward Mamba backbone (FB-Mamba)~\cite{wu2026fbmamba}, which replaces the convolutional feature extractor with a selective state-space model. 
Two Mamba branches~\cite{gu2023mamba} process the input sequence in opposite temporal directions, producing two latent representations $H_{\mathrm{fwd}}, H_{\mathrm{bwd}} \in \mathbb{R}^{T \times d}$, where $T$ is the sequence length and $d$ is the hidden dimension of each branch.
These outputs are fused by a learned sigmoid gate $\alpha = \sigma(W_\alpha[H_{\mathrm{fwd}}; H_{\mathrm{bwd}}])$, where $[H_{\mathrm{fwd}};H_{\mathrm{bwd}}] \in \mathbb{R}^{T \times 2d}$ denotes the concatenation of the branch outputs, $W_{\alpha}$ is a learnable projection that maps the representation back to dimension $d$, and $\sigma(\cdot)$ is the sigmoid function.
The final latent representation is given by
\begin{equation}
    H_{\mathrm{out}} = \mathrm{LayerNorm}\big(W_{\mathrm{out}}(\alpha \odot H_{\mathrm{fwd}} + (1-\alpha)\odot H_{\mathrm{bwd}})\big),
\label{eq:fbmamba}
\end{equation}
where $\odot$ denotes the element-wise multiplication, $W_{out}$ is a learnable output projection applied after gated fusion, and $\mathrm{LayerNorm}(\cdot)$ normalizes the result across the feature dimension.
The fused representation is average-pooled and projected into the same $n$-dimensional embedding used by the CNN backbone. This operation defines the final embedding that is passed to the fully-connected classification layer.


\subsection{Code Division Modulation Layer (CDML)}
\label{ssec:cdml}

In the proposed CL setup, embeddings are vulnerable to inference attacks and catastrophic forgetting, since the latent feature space associated with a given class can be accessed and altered during subsequent fine-tuning.

To address these issues, a Code Division Modulation Layer (CDML)~\cite{milani2026cdml} is inserted between the embedding and classification stages.
For task $k$, the embedding $h \in \mathbb{R}^n$ is modulated element-wise by a task-specific binary sequence $s_k \in \{-1,+1\}^n$,
\begin{equation}
m = s_k \odot h,
\label{eq:cdml}
\end{equation}
where the sequences are constructed to be mutually near-orthogonal, $\frac{1}{n}\, s_k \cdot s_j \approx 0,\; \forall k\neq j$. 

The design is inspired by Direct Sequence Code Division Multiple Access (DS-CDMA)~\cite{viterbi1995cdma}, whose low probability of interception results from spreading information using pseudo-random sequences.
Each task $k$ has a secret key $K_k$, a random 128-bit string, which replaces the 32-bit seeds of~\cite{milani2026cdml}, whose sequences can be enumerated. It is worth mentioning that the length of the key can be changed and adapted according to the desired level of robustness (indeed, this implementation choice does not limit the generalizability of the approach).

The sequence $s_k$ is generated from $K_k$ with the keyed hash HMAC-SHA256~\cite{krawczyk2010hkdf}, applied to a counter:
\begin{equation}
s_k = \mathrm{sign}\Big(\big[\,\mathrm{HMAC}(K_k,0)\,\|\,\mathrm{HMAC}(K_k,1)\,\|\cdots\big]_{1:n}\Big),
\label{eq:key_expansion}
\end{equation}
where $\|$ denotes concatenation, $[\cdot]_{1:n}$ keeps the first $n$ bits, and $\mathrm{sign}(\cdot)$ maps each bit $1$ to $+1$ and $0$ to $-1$.
The resulting sequences behave as random sign vectors; hence, sequences of different tasks are near-orthogonal, with $\frac{1}{n}\, s_k \cdot s_j$ of the order of $1/\sqrt{n}$.
The authority retains $K_k$ and transmits only $s_k$ to authorized terminals through a secure channel.

Similarly to gradient-projection approaches in Continual Learning~\cite{farajtabar2020orthogonal,saha2021gradient}, which explicitly constrain updates to subspaces orthogonal to previous tasks' gradients, CDML reduces forgetting since the orthogonality of latents is preserved across different tasks.
When all classes are learned jointly, the embedding network tends to separate them by reducing the covariance between their representations. 
This separation is no longer guaranteed when classes are learned in different stages, since the representations of new classes may overlap with those learned previously.
With modulation, the latent $m_{q,k} = s_k \odot h_{q,k}$ for class/user $q$ of task $k$ is guaranteed to be uncorrelated with those of the other classes learned during stages $j<k$, i.e., 
\[
    E\left[(h_{p,j} - \bar{h}_{p,j})^T s_j^T \cdot s_k (h_{q,k} - \bar{h}_{q,k})\right] \rightarrow 0,
\]
where $\bar{h}_{q,k}$ is the centroid of class $q$.
In this way, the probability that the network parameters associated with previous tasks $j<k$ are corrupted is minimized.
At the same time, modulation spreads the information across the latent dimensions, thus reducing the possibility of interpreting the latent representation without the spreading sequence $s_k$.
Multiple authentication systems can identify different sets of users depending on the subset of available keys.

\subsection{Wavelet Generative Replay (WGR)}
\label{ssec:wgr}

However, the CDML approach provides limited plasticity and robustness to forgetting when adapting the network parameters to subsequent tasks.
As a consequence, the approach proposed in~\cite{milani2026cdml} resorts to a standard replay strategy to mitigate the performance degradation.

Better results can be achieved using Wavelet Generative Replay (WGR), which can be combined with CDML to ensure robustness against privacy attacks.
The method follows the classical pseudo-rehearsal principle of synthesizing replay samples from a compact statistical summary rather than storing raw samples~\cite{zhu2021prototype,delange2021continual}.
WGR fits statistics directly to the wavelet coefficients of real training data.
Each window is decomposed using a level-$J$ Daubechies-4 Discrete Wavelet Transform (with $J=3$) into approximation coefficients $a_{ch}$ and detail coefficients $d_{ch}^{(j)}$, with $j \in \{1,\dots ,J\}$, for each channel $ch$.
The class-wise mean and standard deviation $(\mu_{c,ch}, \sigma_{c,ch})$ of $a_{ch}(x)$ and task-wise statistics $(\nu_{ch}^{(j)},\tau_{ch}^{(j)})$ of $d_{ch}^{(j)}$ are stored by the model.
Synthetic coefficients are sampled as 
\begin{equation}
    \hat{a}_{ch} = \mu_{c,ch} + \sigma_{c,ch} \odot \varepsilon, \qquad \hat{d}_{ch}^{(j)} = \nu_{ch}^{(j)}+ \tau_{ch}^{(j)} \odot \varepsilon_j,
\end{equation}
with $\varepsilon, \varepsilon_j \sim \mathcal{N}(0,I)$, and reconstructed with the inverse Discrete Wavelet Transform.
Within the CDML framework, each synthetic sample can then be modulated with the CDML sequence $s_{k'}$ of its corresponding task $k'$.
Synthetic samples from all previous tasks are then combined with the training data of the current task $k$.

\subsection{Low-Rank Adaptation}
\label{ssec:lora}

While WGR mitigates forgetting through replay, it does not remove its underlying cause: the backbone and classifier are still updated at every task, leaving the shared parameters susceptible to drift.
Low-Rank Adaptation (LoRA)~\cite{hu2021lora} addresses this issue at its source by decoupling task-specific updates from the shared weights entirely.
For a linear layer with frozen weight matrix $W \in \mathbb{R}^{d_{\text{out}}\times d_{\text{in}}}$, LoRA augments the layer with a task-specific low-rank correction,
\begin{equation}
    y = Wx + B_k A_k x,
\label{eq:lora}
\end{equation}
where $A_k \in \mathbb{R}^{r\times d_{\text{in}}}$ and $B_k \in \mathbb{R}^{d_{\text{out}}\times r}$ are the task-$k$ adapter matrices.
Adapters are placed on both the embedding and classification linear layers. 
The first task is trained normally; from the second one onward, the backbone is permanently frozen and an independent LoRA adapter pair is trained for each task. 
As with the CDML sequence $s_k$ of~\cite{milani2026cdml}, correct classification requires selecting the adapter pair corresponding to the sample's task.

\begin{figure}[t]
    \centering
    \includegraphics[width=0.9\linewidth]{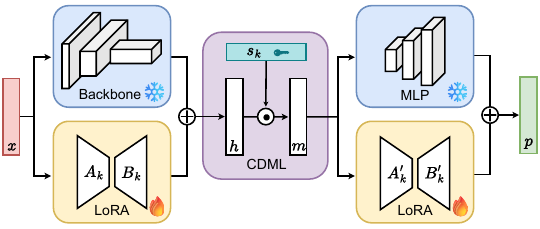}
    \caption{Detailed architecture of CDML+LoRA for a single task $k$. The frozen backbone is augmented with a task-specific LoRA adapter; the CDML layer modulates the resulting embedding $h$ with sequence $s_k$ to produce the modulated representation $m$. Another task-specific LoRA adapter is included in the frozen fully-connected classifier, to compute the identity classification.}
    \label{fig:network}
\end{figure}

CDML and LoRA address different aspects of the privacy-forgetting trade-off, namely privacy preservation and task adaptation, respectively.
The two mechanisms are combined by inserting the modulation layer between the two LoRA-adapted layers. 
Let $z$ denote the feature vector extracted by the frozen backbone and fed to the embedding layer. 
The output $\hat{y}_k$ for task $k$ is computed as 
\begin{equation}
    \hat{y}_k = \mathrm{LoRALinear}^{\mathrm{clf}}_k\big(s_k \odot \mathrm{LoRALinear}^{\mathrm{emb}}_k(z)\big),
\label{eq:cdml_lora}
\end{equation}
where $s_k$ is the CDML modulation sequence of task $k$, while $\mathrm{LoRALinear}^{\mathrm{emb}}_k(\cdot)$ and $\mathrm{LoRALinear}^{\mathrm{clf}}_k(\cdot)$ are the LoRA-adapted embedding and classification layers, respectively.
We refer to this configuration as CDML+LoRA, whose architecture is shown in Fig.~\ref{fig:network}.
Both methods can help reduce the privacy leakage: CDML conceals the embedding, while LoRA adapters mitigate the forgetting issue by isolating task-specific updates.
Experimental results and ablation studies reported in Section~\ref{sec:results} show how protecting or sharing either component affects privacy leakage and quantify the contribution of each component to MIA resilience.

We further introduce the variant WGR-CDML+LoRA, which combines all three mechanisms by training the LoRA layers for past tasks with the samples synthesized using the WGR method described in Section~\ref{ssec:wgr}.

\section{Membership Inference Attacks}
\label{sec:attacks}

We evaluate the privacy leakage of the considered continual learning methods through Membership Inference Attacks (MIAs). 
Given a trained model and a candidate sample, an MIA aims to determine whether the sample was used during training. 
We consider attacks based on the model's output scores, as well as attacks exploiting multiple shadow models. 
We also investigate how the attacker's knowledge of the task-specific secrets used by CDML and LoRA affects membership inference.

\subsection{Attack Algorithms}
\label{subsec:mia_attacks}
Let $p_f(x')=\mathrm{softmax}(f(x'))$ denote the output probability distribution of model $f$ for an input window $x'$, as observed by the attacker. 
Given a candidate window $x$ and its identity label $y$, the attacker queries the deployed network and observes $p_f(x)$. We consider six attack variants, described below.

\subsubsection{Loss-based attack}
Following the threshold-based attack~\cite{yeom2018privacy}, we use the negative cross-entropy loss as the membership score:
\begin{equation}
    s_{\mathrm{loss}}(x,y)
    = -\ell(p_f(x),y),
\end{equation}
where $\ell$ denotes the cross-entropy loss.
Samples with higher scores (i.e., lower classification losses) are considered more likely to belong to the training set.

\subsubsection{Entropy attack}
This attack~\cite{song2020systematic} uses the entropy of the predicted class distribution as a measure of model uncertainty:
\begin{equation}
    s_{\mathrm{ent}}(x) = -H(p_f(x)),
\end{equation}
where $H(\cdot)$ denotes Shannon entropy. 
The negative sign ensures that lower-entropy predictions receive higher membership scores. 
Unlike the loss-based attack, this variant does not require the ground-truth identity.

\subsubsection{Modified entropy attack}
This attack~\cite{song2020systematic} incorporates the ground-truth identity and weights the contribution of the correct class differently from those of the incorrect classes. 
Let $p_y$ denote the predicted probability of the true class and $p_c$ the probability of class $c$.
The membership score is 
\begin{equation}
    s_{\mathrm{ment}}(x,y) =(1-p_y)\log p_y +\sum_{c\ne y}p_c\log(1-p_c).
\end{equation}
This score captures both the confidence assigned to the correct identity and the distribution of probability mass among competing identities.

\subsubsection{Label-only attack}
To assess leakage when confidence scores are unavailable, we consider a label-only attack~\cite{choquette2021label} that accesses only the predicted identity. 
The attacker evaluates the original window and a set of perturbed versions obtained through small temporal circular shifts ($\pm 8$ samples), amplitude scaling by a factor in $[0.9,1.1]$, and additive Gaussian noise with standard deviation $\sigma=0.1$. 
The membership score is the fraction of queries for which the predicted identity matches the ground truth.
A higher fraction indicates a more stable prediction and is used as evidence of membership.

\subsubsection{Likelihood-ratio attack (LiRA)}
We additionally consider LiRA~\cite{carlini2022mia}, which estimates the likelihood of observing a model's confidence score under the member and non-member hypotheses. 
We employ the logit-scaled confidence 
\begin{equation}
    \phi(x,y) = \log \frac{p_y}{1-p_y},
\end{equation}
where $p_y$ is the probability assigned to the true identity.
Unlike single-model threshold attacks, LiRA uses shadow models trained on alternative splits of the data to estimate the distributions of $\phi(x,y)$ for members and non-members.

We evaluate two variants. 
The \textit{online} variant compares the estimated member and non-member likelihoods through their log-likelihood ratio,
\begin{equation}
    s_{\mathrm{LiRA}}^{\mathrm{on}}(x,y) = \log \frac{p(\phi(x,y)\mid \mathcal{H}_{\mathrm{in}})}{p(\phi(x,y)\mid \mathcal{H}_{\mathrm{out}})},
\end{equation}
where $\mathcal{H}_{\mathrm{in}}$ and $\mathcal{H}_{\mathrm{out}}$ denote the member and non-member hypotheses, respectively. 
The \textit{offline} variant estimates only the non-member distribution and scores a sample according to its standardized deviation from that distribution:
\begin{equation}
    s_{\mathrm{LiRA}}^{\mathrm{off}}(x,y) = \frac{\phi(x,y)-\mu_{\mathrm{out}}}{\sigma_{\mathrm{out}}},
\end{equation}
where $\mu_{\mathrm{out}}$ and $\sigma_{\mathrm{out}}$ are the estimated mean and standard deviation of the non-member scores, respectively.

\subsection{Threat Model}
\label{subsec:threat_model}
\label{subsec:adversarial_scenarios}

The system model is defined as follows.
An enrolling authority trains the model sequentially and distributes it to the identification terminals.
The shared parameters $\theta$ (backbone and base weights of the embedding and classification layers) are common to all terminals.
A terminal authorized for task $k$ additionally holds the task-specific components: the modulation sequence $s_k$ and, for LoRA-based configurations, the adapter pair $(A_k,B_k)$ of both adapted layers.
Since $n=128$, $s_k$ has as many bits as the key from which it is generated (Section~\ref{ssec:cdml}), so storing the sequence on the terminal does not reduce the search space of an adversary.
Given an input window, an authorized terminal returns the identity scores of the subjects of task $k$.

The goal of the adversary is to decide whether a candidate window $x$ of a subject with identity $y$ belonging to task $k$ was used to train the model (Section~\ref{subsec:mia_attacks}).
In line with Kerckhoffs' principle~\cite{kerckhoffs1883}, the adversary knows the architecture, the training procedure, the sequence generator, and the shared parameters $\theta$, and holds labeled candidate windows.
The adversaries below differ only in the task-specific components available to them, and are listed in order of increasing capability.

\textit{No-key.}
The adversary can evaluate the shared model but holds neither $s_k$ nor the adapters of task $k$; it therefore uses the sequence of an incorrect (random) key and, for LoRA-based methods, queries the model without adapters.
For LoRA-based configurations, the data of every task $k\geq 2$ influence only that task's adapters, so this adversary queries parameters that never observed the target data.
This scenario therefore measures whether the publicly available part of the system leaks membership; resistance in this scenario is a necessary condition for the access-control argument, but it does not demonstrate robustness to a strong adversary.

\textit{Peer-key.}
The adversary is a legitimate terminal for another task $j\neq k$ and queries task-$k$ candidates using $s_j$ and the adapters of task $j$.
We evaluate all ordered pairs of distinct tasks.
Since task keys are drawn independently, $s_j$ is unrelated to $s_k$; the scenario measures cross-task leakage through the components that a peer legitimately holds.

\textit{Stolen weights.}
The adversary extracts everything stored on a task-$k$ terminal except the sequence, i.e., $\theta$ and the adapters $(A_k,B_k)$, as in a deployment where only $s_k$ is kept in protected hardware.
It also knows $n_{\mathrm{known}}$ labeled windows of task $k$, e.g., its own enrollment data, disjoint from the candidate windows.
Since $s_k$ only flips the signs of the embedding before a linear classifier, the adversary can fit the sequence to the known windows: starting from a random sequence, it repeatedly flips the element that most decreases the cross-entropy on these windows until no further flip reduces it.
The recovered sequence need not coincide with $s_k$; it need only be functionally equivalent. The adversary then runs the membership attacks with it.

\textit{Compromised key.}
The adversary holds $s_k$ and the adapters of task $k$, and thus has the same white-box access to the task-$k$ model as an authorized terminal.
This is the strongest scenario and the upper bound on leakage.
It is also the access level at which the baselines without task-specific components are evaluated, since any terminal of those systems exposes the full model; the equal-access comparison across methods is therefore made under this scenario, while the other three scenarios quantify what restricting access to the task-specific components adds.
\section{Experimental Setup}
\label{sec:experiments}

In this section, we describe the datasets, the training procedure of the compared methods, the protocol used to attack the trained models, and the metrics used to measure accuracy and privacy leakage.

\subsection{Datasets}
Experiments are conducted on three Inertial Measurement Unit (IMU) gait identification datasets, whose characteristics are summarized in Table~\ref{tab:datasets}: 
\begin{itemize}[leftmargin=0pt, label={}]
    \item \textbf{whuGAIT}~\cite{zou2020gaitcnn}. 
    We include dataset \#1 of whuGAIT in the experiments, which contains IMU data (accelerometer, gyroscope, magnetometer) for 118 subjects collected with smartphone devices during real-world, unconstrained walking and is commonly used as a gait identification benchmark. 
    \item \textbf{UCI-HAR}~\cite{ucihar2013}.
    The dataset includes data for 30 subjects performing six activities with a waist-mounted smartphone, recording 3-axis accelerometer and gyroscope signals; we repurpose the walking segments for subject identification.
    \item \textbf{WISDM}~\cite{weiss2019wisdm}.
    The dataset contains accelerometer and gyroscope recordings for 51 subjects performing 18 activities with smartphone and smartwatch devices, designed to support both activity recognition and biometric identification tasks.
\end{itemize}

\begin{table}[t]
\centering
\caption{Dataset summary: total subjects, window size, sampling rate, and per-task split. Subjects are split into four sequential, disjoint groups per dataset.}
\label{tab:datasets}
\begin{tabular}{lccc}
\toprule
Property & whuGAIT & UCI-HAR & WISDM \\
\midrule
Subjects & 118 & 30 & 51 \\
Window size (samples) & 128 & 128 & 200 \\
Sampling rate & 50 Hz & 50 Hz & 20 Hz \\
\midrule
Task 1 - subjects & 1-30  & 1-8  & 1-13    \\
Task 2 - subjects & 31-60 & 9-16 & 14-26   \\
Task 3 - subjects & 61-90 & 17-23 & 27-39   \\
Task 4 - subjects & 91-118 & 24-30 & 40-51   \\
\bottomrule
\end{tabular}
\end{table}

It is worth noting that UCI-HAR and WISDM contain fewer samples per class, which leads to greater variation across runs.
For consistency across datasets, we retain only the 3-axis accelerometer and gyroscope signals acquired from smartphone devices in all experiments, restricting UCI-HAR and WISDM to their walking segments.
For each dataset, subjects are split into four approximately equal, disjoint groups, each defining one Continual Learning task.

Within each subject, windows are assigned to the training, validation, and test sets so that no raw sample is shared across sets.
Since consecutive windows overlap by 50\% in UCI-HAR and whuGAIT, a random split would place nearly identical windows in the training and test sets, inflating accuracy and making non-members indistinguishable from members.
We therefore hold out, for each subject, a contiguous 15\% block of the recording as the test set and discard the windows at its borders.
For whuGAIT, we keep the official test set and only remove the 3\% of test windows that overlap a training window.

\subsection{Training procedure}
All models are trained with the Adam optimizer (initial learning rate $\eta_0=10^{-3}$, decayed exponentially by a factor of $\gamma=0.98$ after every epoch), with a batch size of 64 samples, one task at a time, for 100 epochs per task. 
The optimizer and the learning-rate schedule are re-initialized at the beginning of each task. 
A 15\% validation block is held out from the training recordings of each task using the same rule, so that the validation windows share no sample with the training members.
Channel-wise normalization statistics are computed on the training windows of each task and applied to that task's own validation and test windows, so no statistics are shared across tasks.
Training and evaluation are performed using three initialization seeds.
For reproducibility, the task keys of each run are derived from a fixed master key and the run and task identifiers, while in a deployment scenario they would be drawn independently at random.

At test time, the task of every window is assumed to be known. 
The prediction is the highest-scoring class among those of its task, for all compared methods alike (task-incremental evaluation), and the corresponding task identity selects the CDML sequence and the LoRA adapter pair of the proposed configurations.

We compare four groups of methods. 
\emph{Std} denotes standard sequential fine-tuning, either without replay (0\%) or with raw replay of a random 15\% of the training windows from each past task. 
CDML and CDML+LoRA operate without replay, whereas WGR-CDML and WGR-CDML+LoRA incorporate Wavelet Generative Replay: for every past class, 30 synthetic windows are sampled from the stored statistics and mixed with the training data of the current task. 
We further consider several established baselines: EWC~\cite{kirkpatrick2017ewc} ($\lambda=1000$, Fisher information estimated on 500 training windows), LwF~\cite{li2017lwf} (distillation weight 1, temperature 2), iCaRL~\cite{rebuffi2017icarl}, DER, and DER++~\cite{buzzega2020der} ($\alpha=0.3$, $\beta=0.5$). 
iCaRL, DER and DER++ use an exemplar memory with the same capacity as the raw-replay buffer of \emph{Std}. 

As a baseline designed against membership inference, we train \emph{Std} with 15\% raw replay using RelaxLoss~\cite{chen2022relaxloss}, which keeps the training loss close to a target value $\alpha$ so that training samples are not fitted more confidently than unseen ones; $\alpha$ is selected on the validation split so that the accuracy stays close to that of \emph{Std} with 15\% raw replay ($\alpha$ between 0.25 and 1 depending on the setting).

Methods without LoRA layers (\emph{Std} variants, CDML, WGR-CDML and all baselines) update all parameters at every task, without freezing. 
For the LoRA-based configurations, the whole network (backbone, embedding and classifier, together with the first adapter pair) is trained on the first task. 
From the second task on, the backbone and the base weights of the embedding and classifier layers are frozen, and only the adapter pair of the current task is trained, using a rank $r=8$.

\subsection{Attack Evaluation}
\label{subsec:attack_evaluation}

All attacks are performed against the final model, after the completion of the fourth task. 
The attacks target membership rather than task association. Inferring the task of a given subject would require precise knowledge of the per-task distribution, and hence a side-information channel, which departs from the conventional MIA setting.

For each task, we randomly select 200 windows from its training set as members and up to 200 windows from its held-out test set as non-members. 
The same candidate samples are used across attack algorithms and adversarial scenarios to ensure a consistent and paired comparison. 
Results are computed separately for each task and averaged across tasks and random seeds.

For the online and offline LiRA variants, we train $N=64$ shadow models to estimate the member and non-member confidence distributions. 
Due to the computational cost of independently training multiple shadow models, particularly for the FB-Mamba architecture, we restrict LiRA evaluation to GaitCNN. 
The remaining attacks are evaluated on both GaitCNN and FB-Mamba.

For methods with task-specific components, we evaluate membership inference under the four scenarios defined in Section~\ref{subsec:threat_model}.
In the \textit{No-key} and \textit{Peer-key} scenarios, the attack scores are computed from predictions generated with the configuration available to the attacker; in the \textit{Compromised key} scenario, with the correct target configuration.
In the \textit{Stolen weights} scenario, the attacker recovers a sequence as described in Section~\ref{subsec:threat_model} from $n_{\mathrm{known}}=64$ labeled windows of the target task, taken from its validation split and thus disjoint from the candidates, and computes the attack scores with this sequence and the stolen adapters.
Baselines without task-specific components are attacked with full access to the trained model.

\subsection{Evaluation Metrics}
\label{subsec:mia_metrics}
We evaluate membership inference performance using the Area Under the Receiver Operating Characteristic Curve (AUC) and the Equal Error Rate (EER). 
AUC measures the ability of an attack to rank members above non-members, while EER corresponds to the operating point at which the false-positive and false-negative rates coincide. 
AUC and EER values of 50\% correspond to random guessing, indicating no effective discrimination between members and non-members.

Since average-case metrics can hide attacks that confidently identify a few members~\cite{carlini2022mia}, we also report the true-positive rate at low false-positive rates.
A false-positive rate of 1\% can be resolved only with at least 100 non-members per task, which whuGAIT provides (841--945 test windows per task, from which 200 are drawn) but UCI-HAR (65--83) and WISDM (39--46) do not; we therefore report TPR@1\%FPR on whuGAIT and TPR@10\%FPR on all datasets.

\begin{table*}[ht]
\centering
\scriptsize
\caption{Average accuracy (\%) after Task 4 for GaitCNN and FB-Mamba backbones. Values are mean $\pm$ standard deviation over three seeds. All methods are evaluated task-incrementally, and approaches with task-specific components use the correct configuration for each task. Best results are shown in bold.}
\label{tab:accuracy}
\begin{tabular}{lccc|ccc}
\toprule
& \multicolumn{3}{c|}{GaitCNN} & \multicolumn{3}{c}{FB-Mamba} \\
\cmidrule(lr){2-4} \cmidrule(lr){5-7}
Training method & whuGAIT & UCI-HAR & WISDM & whuGAIT & UCI-HAR & WISDM \\
\midrule
Std, 0\% replay & 60.8 $\pm$ 3.7 & 47.8 $\pm$ 2.9 & 41.0 $\pm$ 4.7 & 38.9 $\pm$ 4.6 & 38.6 $\pm$ 3.2 & 36.5 $\pm$ 3.9 \\
Std, 15\% replay & \textbf{92.6 $\pm$ 0.7} & \textbf{94.3 $\pm$ 2.0} & 87.2 $\pm$ 3.0 & 93.4 $\pm$ 0.6 & 98.6 $\pm$ 1.1 & 91.1 $\pm$ 1.2 \\
\midrule
CDML \cite{milani2026cdml} & 71.2 $\pm$ 2.8 & 57.2 $\pm$ 8.5 & 52.2 $\pm$ 2.9 & 38.1 $\pm$ 4.6 & 43.8 $\pm$ 0.4 & 42.3 $\pm$ 3.3 \\
WGR-CDML & 88.5 $\pm$ 0.4 & 81.7 $\pm$ 2.0 & 93.5 $\pm$ 1.4 & 84.5 $\pm$ 1.7 & 87.6 $\pm$ 2.0 & 94.3 $\pm$ 0.6 \\
CDML+LoRA & 91.7 $\pm$ 0.1 & 80.4 $\pm$ 2.9 & 79.3 $\pm$ 4.0 & 87.3 $\pm$ 0.7 & 92.7 $\pm$ 0.5 & 93.8 $\pm$ 0.9 \\
WGR-CDML+LoRA & 91.7 $\pm$ 0.1 & 83.0 $\pm$ 1.3 & 92.1 $\pm$ 2.6 & 86.8 $\pm$ 0.9 & 93.9 $\pm$ 2.1 & 94.6 $\pm$ 0.7 \\
\midrule
EWC \cite{kirkpatrick2017ewc} & 64.2 $\pm$ 3.0 & 57.5 $\pm$ 5.0 & 44.3 $\pm$ 5.1 & 39.6 $\pm$ 2.0 & 39.3 $\pm$ 3.8 & 38.5 $\pm$ 2.2 \\
LwF \cite{li2017lwf} & 91.9 $\pm$ 0.2 & 67.5 $\pm$ 5.7 & 73.2 $\pm$ 2.7 & 85.4 $\pm$ 2.4 & 69.1 $\pm$ 1.2 & 74.3 $\pm$ 0.3 \\
iCaRL \cite{rebuffi2017icarl} & 91.2 $\pm$ 0.5 & 85.2 $\pm$ 3.2 & \textbf{96.7 $\pm$ 0.4} & 92.6 $\pm$ 0.3 & \textbf{100.0 $\pm$ 0.0} & \textbf{98.6 $\pm$ 1.3} \\
DER \cite{buzzega2020der} & 91.6 $\pm$ 0.4 & 80.0 $\pm$ 1.1 & 84.5 $\pm$ 0.7 & \textbf{94.0 $\pm$ 0.3} & 99.4 $\pm$ 0.4 & 94.5 $\pm$ 2.1 \\
DER++ \cite{buzzega2020der} & 91.8 $\pm$ 0.5 & 81.9 $\pm$ 1.8 & 87.3 $\pm$ 2.8 & 93.8 $\pm$ 0.4 & 99.7 $\pm$ 0.5 & 95.8 $\pm$ 1.6 \\
RelaxLoss \cite{chen2022relaxloss} & 92.4 $\pm$ 0.5 & 90.6 $\pm$ 4.8 & 86.1 $\pm$ 3.2 & 92.0 $\pm$ 0.2 & 95.3 $\pm$ 4.7 & 88.5 $\pm$ 1.5 \\
\bottomrule
\end{tabular}
\end{table*}

\section{Results} 
\label{sec:results}

This section evaluates the proposed configurations across both backbone architectures and all three datasets.
We first report the classification accuracy after sequential training across all four tasks.
We then evaluate the robustness of the proposed methods against the analyzed membership inference attacks.
Finally, we report the transmission cost of each mechanism.

\subsection{Continual Learning Accuracy}
\label{ssec:acc_results}

Table~\ref{tab:accuracy} reports the mean identification accuracy across the four tasks after completing sequential training.
Standard fine-tuning without replay forgets most of the previous tasks, and retaining 15\% of the training windows as replay substantially improves accuracy.
CDML alone slightly improves the identification accuracy.
Adding task-specific LoRA adapters yields the largest improvement, with gains of 20.5--27.1 percentage points for GaitCNN and 48.9--51.5 for FB-Mamba, and WGR further improves CDML+LoRA on UCI-HAR and WISDM.
Without retaining raw biometric windows, the proposed configurations outperform 15\% replay on WISDM, match it on whuGAIT with GaitCNN, and remain below it in the other settings.
Exemplar-based methods, in particular iCaRL, remain the strongest accuracy baseline, and RelaxLoss stays close to the accuracy of the replay model it is applied to.
Nevertheless, the substantial improvements over CDML demonstrate the effectiveness of task-specific adaptation and wavelet-based replay in addressing its accuracy limitations. 
These results should be considered alongside the privacy protection to assess the overall trade-off offered by each configuration.

\subsection{Privacy Evaluation}
Tables \ref{tab:mia_gaitcnn} and \ref{tab:mia_fbmamba} report membership inference performance after the last task for GaitCNN and FB-Mamba, respectively, and Table~\ref{tab:mia_tpr} reports the true-positive rate of the strongest attack at low false-positive rates.
The CDML-based configurations are evaluated in the \textit{No-key} scenario, which reflects their intended deployment.
Without the key, the CDML-based configurations remain at chance level, with a mean AUC between 49.4\% and 50.9\% and no single attack above 52.0\%.
The replay- and exemplar-based baselines are clearly exposed, with a mean AUC of up to 61.7\% (DER++), and RelaxLoss reduces the leakage of raw replay only partially (up to 56.4\%); the regularization-based methods leak less but, except for LwF on whuGAIT, adapt much less to new identities.
Even an adversary who holds the target task's key and adapters (\textit{Compromised key}, Table~\ref{tab:mia_ablation}) obtains lower leakage than raw replay, DER, and DER++ in every setting, although not at chance level, since the data of each task are memorized by its adapters.
The four adversaries are compared in Section~\ref{ssec:ablation_results}.

\begin{table*}[t]
\centering
\scriptsize
\setlength{\tabcolsep}{3pt}
\caption{Average AUC (\%) / EER (\%) of the membership inference attacks after the final task using GaitCNN. The CDML-based methods are evaluated in the \textit{No-key} scenario. Values are averaged equally over tasks and seeds. AUC = 50\% and EER = 50\% indicate chance-level attack performance. Values closest to 50\% are bolded, including ties.}
\label{tab:mia_gaitcnn}
\resizebox{\textwidth}{!}{%
\begin{tabular}{llcc|cccc|cccccc}
\toprule
Dataset & Attack & Std, 0\% & Std, 15\% & CDML \cite{milani2026cdml} & WGR-CDML & \makecell{CDML\\+LoRA} & \makecell{WGR-CDML\\+LoRA} & EWC \cite{kirkpatrick2017ewc} & LwF \cite{li2017lwf} & iCaRL \cite{rebuffi2017icarl} & DER \cite{buzzega2020der} & DER++ \cite{buzzega2020der} & \makecell{RelaxLoss\\\cite{chen2022relaxloss}} \\
\midrule
whuGAIT & Loss~\cite{yeom2018privacy} & 52.8\,/\,47.8 & 56.8\,/\,46.4 & \textbf{50.6}\,/\,48.8 & 50.7\,/\,49.1 & 49.3\,/\,\textbf{50.1} & \textbf{49.4}\,/\,50.7 & 51.9\,/\,48.4 & 54.7\,/\,46.9 & 58.7\,/\,44.4 & 57.5\,/\,45.8 & 57.1\,/\,46.3 & 57.0\,/\,45.7 \\
 & Entropy~\cite{song2020systematic} & 51.1\,/\,49.2 & 56.5\,/\,46.5 & 52.0\,/\,48.8 & 49.2\,/\,51.4 & 50.7\,/\,49.3 & \textbf{49.8}\,/\,\textbf{50.6} & 51.3\,/\,48.9 & 52.4\,/\,48.2 & 57.5\,/\,45.0 & 56.6\,/\,46.2 & 56.2\,/\,46.5 & 55.6\,/\,45.7 \\
 & Mod. entropy~\cite{song2020systematic} & 52.7\,/\,48.1 & 56.8\,/\,46.4 & \textbf{50.2}\,/\,49.2 & 50.9\,/\,48.5 & 49.1\,/\,\textbf{50.6} & 49.2\,/\,50.7 & 52.1\,/\,48.2 & 54.1\,/\,47.1 & 58.7\,/\,44.4 & 57.5\,/\,45.8 & 57.1\,/\,46.2 & 56.9\,/\,46.0 \\
 & Label-only~\cite{choquette2021label} & 51.2\,/\,48.9 & 55.5\,/\,46.4 & 50.7\,/\,49.4 & \textbf{50.1}\,/\,\textbf{49.9} & 50.2\,/\,49.8 & \textbf{50.1}\,/\,\textbf{49.9} & 51.0\,/\,49.1 & 51.6\,/\,48.9 & 57.0\,/\,44.7 & 56.2\,/\,46.5 & 55.9\,/\,45.9 & 55.9\,/\,46.4 \\
 & LiRA (offline) \cite{carlini2022mia} & 51.9\,/\,48.5 & 58.4\,/\,45.1 & 51.0\,/\,49.1 & \textbf{50.7}\,/\,49.1 & 48.9\,/\,50.9 & 48.9\,/\,51.3 & 51.6\,/\,\textbf{49.2} & 54.9\,/\,47.9 & 59.7\,/\,43.4 & 59.7\,/\,44.3 & 59.4\,/\,43.8 & 57.7\,/\,44.8 \\
 & LiRA (online) \cite{carlini2022mia} & 51.5\,/\,49.3 & 54.1\,/\,47.4 & 50.9\,/\,49.1 & 50.5\,/\,49.2 & 51.2\,/\,48.8 & \textbf{50.4}\,/\,\textbf{50.4} & 50.5\,/\,\textbf{49.6} & 53.7\,/\,47.7 & 57.2\,/\,45.3 & 59.3\,/\,44.0 & 59.3\,/\,44.2 & 52.7\,/\,48.9 \\
\midrule
UCI-HAR & Loss~\cite{yeom2018privacy} & 52.8\,/\,48.5 & 58.3\,/\,44.1 & 50.5\,/\,49.8 & \textbf{50.2}\,/\,49.8 & \textbf{49.8}\,/\,49.8 & \textbf{49.8}\,/\,\textbf{50.0} & 52.7\,/\,47.8 & 52.6\,/\,48.7 & 55.1\,/\,46.5 & 61.5\,/\,41.7 & 62.5\,/\,40.3 & 56.5\,/\,45.1 \\
 & Entropy~\cite{song2020systematic} & 53.0\,/\,47.6 & 58.3\,/\,44.4 & \textbf{49.8}\,/\,\textbf{49.8} & 50.3\,/\,49.1 & 49.6\,/\,48.6 & 49.7\,/\,48.8 & 52.7\,/\,48.0 & 53.1\,/\,47.7 & 54.3\,/\,47.0 & 55.1\,/\,45.7 & 56.0\,/\,44.5 & 55.8\,/\,46.8 \\
 & Mod. entropy~\cite{song2020systematic} & 52.5\,/\,48.9 & 58.3\,/\,43.3 & 50.6\,/\,49.5 & 50.2\,/\,51.0 & \textbf{50.0}\,/\,\textbf{50.0} & 49.9\,/\,50.1 & 52.5\,/\,48.2 & 52.2\,/\,49.1 & 55.0\,/\,46.9 & 61.6\,/\,41.7 & 62.5\,/\,40.2 & 56.4\,/\,45.2 \\
 & Label-only~\cite{choquette2021label} & \textbf{50.0}\,/\,\textbf{50.0} & 53.6\,/\,46.3 & 50.3\,/\,49.7 & 50.2\,/\,49.8 & 49.9\,/\,50.1 & 49.9\,/\,50.1 & 50.1\,/\,49.9 & 50.4\,/\,49.6 & 51.8\,/\,48.3 & 55.7\,/\,45.9 & 55.8\,/\,45.7 & 53.1\,/\,47.1 \\
 & LiRA (offline) \cite{carlini2022mia} & 53.7\,/\,46.5 & 60.2\,/\,42.7 & 50.8\,/\,49.7 & 51.0\,/\,49.7 & \textbf{50.0}\,/\,\textbf{49.9} & 50.1\,/\,50.2 & 52.9\,/\,47.6 & 54.8\,/\,46.8 & 58.5\,/\,43.4 & 64.5\,/\,39.7 & 64.5\,/\,39.6 & 58.9\,/\,43.6 \\
 & LiRA (online) \cite{carlini2022mia} & 53.0\,/\,46.7 & 57.8\,/\,44.7 & 51.0\,/\,48.3 & 50.7\,/\,48.5 & 50.2\,/\,\textbf{50.3} & \textbf{50.1}\,/\,50.7 & 52.7\,/\,48.8 & 55.6\,/\,47.1 & 58.6\,/\,43.7 & 63.0\,/\,41.9 & 64.4\,/\,40.6 & 57.8\,/\,44.7 \\
\midrule
WISDM & Loss~\cite{yeom2018privacy} & 52.9\,/\,48.7 & 57.6\,/\,45.2 & 50.3\,/\,50.7 & \textbf{50.2}\,/\,49.5 & 50.4\,/\,\textbf{50.0} & 50.4\,/\,49.6 & 52.8\,/\,49.9 & 52.5\,/\,48.1 & 56.8\,/\,44.3 & 60.8\,/\,41.9 & 62.8\,/\,40.6 & 55.4\,/\,45.8 \\
 & Entropy~\cite{song2020systematic} & 50.3\,/\,50.6 & 57.4\,/\,45.4 & \textbf{50.1}\,/\,\textbf{50.0} & 50.5\,/\,49.0 & 48.8\,/\,51.3 & 48.8\,/\,50.7 & 51.1\,/\,50.8 & 52.5\,/\,48.1 & 57.9\,/\,44.1 & 56.7\,/\,45.0 & 58.9\,/\,44.8 & 53.9\,/\,47.0 \\
 & Mod. entropy~\cite{song2020systematic} & 53.1\,/\,48.8 & 57.6\,/\,45.3 & 50.7\,/\,49.3 & \textbf{50.1}\,/\,\textbf{49.8} & 50.4\,/\,50.3 & 50.4\,/\,50.3 & 52.7\,/\,49.6 & 51.9\,/\,49.0 & 56.6\,/\,44.0 & 60.8\,/\,42.1 & 63.0\,/\,41.0 & 55.5\,/\,46.5 \\
 & Label-only~\cite{choquette2021label} & 51.1\,/\,48.9 & 52.2\,/\,47.8 & 50.3\,/\,49.8 & \textbf{49.9}\,/\,\textbf{50.1} & \textbf{49.9}\,/\,\textbf{50.1} & \textbf{49.9}\,/\,\textbf{50.1} & 51.2\,/\,48.8 & 51.0\,/\,49.0 & 52.9\,/\,47.7 & 54.3\,/\,46.9 & 55.2\,/\,46.0 & 52.8\,/\,47.9 \\
 & LiRA (offline) \cite{carlini2022mia} & 55.2\,/\,46.5 & 59.4\,/\,43.6 & \textbf{49.8}\,/\,51.3 & 50.7\,/\,49.5 & \textbf{50.2}\,/\,49.7 & 50.3\,/\,\textbf{49.8} & 56.3\,/\,44.7 & 55.4\,/\,47.9 & 60.5\,/\,42.0 & 64.0\,/\,40.7 & 66.5\,/\,37.4 & 57.2\,/\,44.6 \\
 & LiRA (online) \cite{carlini2022mia} & 56.3\,/\,46.3 & 56.6\,/\,46.7 & 51.5\,/\,47.9 & \textbf{49.3}\,/\,51.7 & 51.1\,/\,49.1 & 51.1\,/\,\textbf{49.3} & 53.9\,/\,49.1 & 55.7\,/\,47.3 & 63.6\,/\,40.9 & 61.6\,/\,41.6 & 63.6\,/\,40.9 & 56.9\,/\,45.3 \\
\bottomrule
\end{tabular}}
\end{table*}

\begin{table*}[t]
\centering
\scriptsize
\setlength{\tabcolsep}{3pt}
\caption{Average AUC (\%) / EER (\%) of the membership inference attacks after the final task using FB-Mamba. The CDML-based methods are evaluated in the \textit{No-key} scenario. Values are averaged equally over tasks and seeds. AUC = 50\% and EER = 50\% indicate chance-level attack performance. Values closest to 50\% are bolded, including ties.}
\label{tab:mia_fbmamba}
\resizebox{\textwidth}{!}{%
\begin{tabular}{llcc|cccc|cccccc}
\toprule
Dataset & Attack & Std, 0\% & Std, 15\% & CDML \cite{milani2026cdml} & WGR-CDML & \makecell{CDML\\+LoRA} & \makecell{WGR-CDML\\+LoRA} & EWC \cite{kirkpatrick2017ewc} & LwF \cite{li2017lwf} & iCaRL \cite{rebuffi2017icarl} & DER \cite{buzzega2020der} & DER++ \cite{buzzega2020der} & \makecell{RelaxLoss\\\cite{chen2022relaxloss}} \\
\midrule
whuGAIT & Loss~\cite{yeom2018privacy} & 52.3\,/\,48.0 & 57.0\,/\,45.0 & 50.8\,/\,48.8 & \textbf{50.3}\,/\,\textbf{49.9} & \textbf{49.7}\,/\,50.4 & 50.6\,/\,48.9 & 53.3\,/\,47.3 & 54.0\,/\,47.2 & 58.8\,/\,44.2 & 59.7\,/\,43.0 & 58.2\,/\,45.6 & 56.6\,/\,45.6 \\
 & Entropy~\cite{song2020systematic} & 51.7\,/\,48.8 & 56.9\,/\,44.9 & 49.7\,/\,49.7 & 48.6\,/\,51.2 & 48.7\,/\,\textbf{50.0} & 49.2\,/\,50.4 & 50.7\,/\,49.4 & \textbf{50.1}\,/\,49.9 & 58.0\,/\,44.5 & 59.5\,/\,43.2 & 58.1\,/\,45.7 & 55.7\,/\,46.8 \\
 & Mod. entropy~\cite{song2020systematic} & 52.0\,/\,48.3 & 57.0\,/\,45.2 & 50.8\,/\,48.6 & 50.6\,/\,\textbf{49.9} & \textbf{50.0}\,/\,50.3 & 50.5\,/\,48.8 & 53.1\,/\,48.0 & 53.6\,/\,47.5 & 58.7\,/\,44.3 & 59.7\,/\,43.1 & 58.1\,/\,45.5 & 56.4\,/\,45.5 \\
 & Label-only~\cite{choquette2021label} & 50.2\,/\,49.8 & 54.1\,/\,45.9 & \textbf{50.1}\,/\,\textbf{49.9} & 49.5\,/\,50.5 & 50.4\,/\,49.6 & 50.2\,/\,49.8 & 50.2\,/\,49.8 & 50.7\,/\,49.3 & 56.5\,/\,43.7 & 54.0\,/\,46.0 & 54.2\,/\,45.9 & 53.4\,/\,46.9 \\
\midrule
UCI-HAR & Loss~\cite{yeom2018privacy} & 54.8\,/\,47.2 & 60.2\,/\,42.5 & 48.7\,/\,51.1 & \textbf{49.8}\,/\,\textbf{49.9} & 50.7\,/\,\textbf{50.1} & 50.7\,/\,\textbf{50.1} & 53.8\,/\,47.7 & 49.2\,/\,50.5 & 54.9\,/\,46.9 & 59.2\,/\,42.5 & 58.6\,/\,43.1 & 54.0\,/\,47.5 \\
 & Entropy~\cite{song2020systematic} & 52.9\,/\,48.5 & 60.0\,/\,42.6 & 51.3\,/\,48.2 & 49.6\,/\,50.2 & 50.3\,/\,\textbf{49.9} & 50.3\,/\,\textbf{49.9} & 53.2\,/\,46.8 & \textbf{50.0}\,/\,50.9 & 55.0\,/\,46.6 & 59.2\,/\,42.6 & 58.6\,/\,43.3 & 52.8\,/\,47.8 \\
 & Mod. entropy~\cite{song2020systematic} & 55.0\,/\,46.6 & 60.4\,/\,42.3 & 48.7\,/\,51.2 & \textbf{49.8}\,/\,50.7 & 50.7\,/\,\textbf{50.1} & 50.7\,/\,\textbf{50.1} & 53.5\,/\,47.5 & 49.6\,/\,50.3 & 54.7\,/\,47.5 & 59.2\,/\,42.2 & 58.6\,/\,43.3 & 53.9\,/\,47.9 \\
 & Label-only~\cite{choquette2021label} & \textbf{50.0}\,/\,\textbf{50.0} & 50.4\,/\,49.6 & 50.1\,/\,49.8 & 50.5\,/\,49.5 & \textbf{50.0}\,/\,\textbf{50.0} & \textbf{50.0}\,/\,\textbf{50.0} & 50.2\,/\,49.8 & \textbf{50.0}\,/\,\textbf{50.0} & 50.6\,/\,49.4 & 49.8\,/\,50.2 & 50.4\,/\,49.6 & 52.8\,/\,47.3 \\
\midrule
WISDM & Loss~\cite{yeom2018privacy} & 53.6\,/\,46.3 & 56.3\,/\,46.0 & 49.6\,/\,50.3 & 49.1\,/\,\textbf{50.0} & \textbf{49.7}\,/\,49.3 & \textbf{49.7}\,/\,49.3 & 54.0\,/\,48.1 & 51.2\,/\,48.8 & 54.9\,/\,45.7 & 54.6\,/\,46.2 & 55.8\,/\,46.1 & 53.0\,/\,47.9 \\
 & Entropy~\cite{song2020systematic} & 52.5\,/\,48.2 & 56.0\,/\,46.2 & 50.4\,/\,48.9 & \textbf{49.8}\,/\,\textbf{49.6} & \textbf{49.8}\,/\,51.0 & \textbf{49.8}\,/\,51.0 & 53.6\,/\,48.4 & 51.0\,/\,48.6 & 54.9\,/\,46.1 & 54.6\,/\,46.4 & 55.7\,/\,45.6 & 52.3\,/\,48.9 \\
 & Mod. entropy~\cite{song2020systematic} & 53.4\,/\,47.1 & 56.4\,/\,45.3 & 49.6\,/\,\textbf{50.1} & 49.2\,/\,50.5 & \textbf{49.8}\,/\,49.5 & \textbf{49.8}\,/\,49.5 & 54.2\,/\,46.5 & 50.8\,/\,50.2 & 54.7\,/\,45.7 & 54.7\,/\,46.2 & 55.9\,/\,45.6 & 53.0\,/\,48.0 \\
 & Label-only~\cite{choquette2021label} & 50.5\,/\,49.5 & 50.5\,/\,49.4 & 50.2\,/\,49.8 & 49.6\,/\,50.3 & 49.6\,/\,50.4 & 49.6\,/\,50.4 & 50.7\,/\,49.3 & 50.9\,/\,49.1 & 51.0\,/\,48.8 & 49.9\,/\,\textbf{50.1} & \textbf{50.0}\,/\,\textbf{50.1} & 50.7\,/\,49.3 \\
\bottomrule
\end{tabular}}
\end{table*}

\begin{table*}[t]
\centering
\scriptsize
\caption{True-positive rate (\%) at a low false-positive rate of the strongest attack (highest mean TPR among those of Tables~\ref{tab:mia_gaitcnn} and~\ref{tab:mia_fbmamba}) after the final task, in the same scenarios. TPR@1\%FPR is reported only for whuGAIT, whose test sets contain enough non-members to resolve it. Chance level equals the FPR. Values are mean $\pm$ standard deviation over three seeds; lowest values are bolded.}
\label{tab:mia_tpr}
\begin{tabular}{lcccc|cccc}
\toprule
& \multicolumn{4}{c|}{GaitCNN} & \multicolumn{4}{c}{FB-Mamba} \\
\cmidrule(lr){2-5} \cmidrule(lr){6-9}
& \multicolumn{2}{c}{whuGAIT} & UCI-HAR & WISDM & \multicolumn{2}{c}{whuGAIT} & UCI-HAR & WISDM \\
Method & @1\% & @10\% & @10\% & @10\% & @1\% & @10\% & @10\% & @10\% \\
\midrule
Std, 0\% replay & \textbf{2.0 $\pm$ 0.3} & 11.3 $\pm$ 0.4 & 12.3 $\pm$ 0.9 & 16.8 $\pm$ 1.0 & 1.4 $\pm$ 0.4 & 11.9 $\pm$ 2.1 & 15.0 $\pm$ 2.2 & 11.5 $\pm$ 3.3 \\
Std, 15\% replay & 5.0 $\pm$ 0.7 & 17.6 $\pm$ 2.5 & 18.9 $\pm$ 1.6 & 19.8 $\pm$ 1.2 & 2.0 $\pm$ 0.4 & 12.3 $\pm$ 1.7 & 22.4 $\pm$ 8.0 & 16.5 $\pm$ 1.5 \\
\midrule
CDML \cite{milani2026cdml} & 3.1 $\pm$ 1.3 & 11.6 $\pm$ 0.7 & 11.3 $\pm$ 1.3 & 13.1 $\pm$ 0.1 & 1.8 $\pm$ 0.4 & 11.8 $\pm$ 0.3 & \textbf{11.2 $\pm$ 2.1} & 11.8 $\pm$ 1.7 \\
WGR-CDML & 2.2 $\pm$ 0.6 & 11.5 $\pm$ 1.7 & \textbf{10.8 $\pm$ 1.1} & \textbf{10.8 $\pm$ 1.7} & 1.3 $\pm$ 0.8 & \textbf{10.1 $\pm$ 0.6} & \textbf{11.2 $\pm$ 1.4} & \textbf{10.9 $\pm$ 0.4} \\
CDML+LoRA & 2.4 $\pm$ 1.3 & 12.3 $\pm$ 0.7 & 11.8 $\pm$ 1.8 & 12.3 $\pm$ 1.0 & 1.2 $\pm$ 0.4 & 11.5 $\pm$ 1.3 & 11.7 $\pm$ 0.6 & 12.7 $\pm$ 0.6 \\
WGR-CDML+LoRA & 2.5 $\pm$ 0.4 & 11.9 $\pm$ 0.9 & 11.6 $\pm$ 2.2 & 12.4 $\pm$ 0.9 & \textbf{1.0 $\pm$ 0.5} & 10.4 $\pm$ 0.4 & 11.7 $\pm$ 0.6 & 12.7 $\pm$ 0.6 \\
\midrule
EWC \cite{kirkpatrick2017ewc} & 2.2 $\pm$ 0.7 & \textbf{10.5 $\pm$ 2.2} & 13.8 $\pm$ 2.3 & 17.4 $\pm$ 0.3 & 1.8 $\pm$ 0.5 & 12.9 $\pm$ 0.7 & 14.5 $\pm$ 2.0 & 13.1 $\pm$ 3.5 \\
LwF \cite{li2017lwf} & 2.5 $\pm$ 0.3 & 14.5 $\pm$ 3.1 & 15.2 $\pm$ 1.2 & 16.1 $\pm$ 3.0 & 2.1 $\pm$ 1.0 & 11.4 $\pm$ 2.1 & 11.5 $\pm$ 1.6 & 12.3 $\pm$ 1.3 \\
iCaRL \cite{rebuffi2017icarl} & 3.1 $\pm$ 0.4 & 18.0 $\pm$ 2.9 & 20.6 $\pm$ 1.9 & 24.7 $\pm$ 3.3 & 2.5 $\pm$ 0.4 & 14.2 $\pm$ 2.1 & 16.2 $\pm$ 1.5 & 14.1 $\pm$ 0.3 \\
DER \cite{buzzega2020der} & 4.2 $\pm$ 1.4 & 17.9 $\pm$ 1.5 & 23.4 $\pm$ 1.9 & 23.3 $\pm$ 1.9 & 3.1 $\pm$ 0.9 & 14.7 $\pm$ 1.8 & 16.8 $\pm$ 2.4 & 13.3 $\pm$ 5.2 \\
DER++ \cite{buzzega2020der} & 4.3 $\pm$ 0.6 & 15.7 $\pm$ 1.2 & 21.2 $\pm$ 4.1 & 27.1 $\pm$ 1.4 & 1.8 $\pm$ 0.5 & 13.7 $\pm$ 1.1 & 16.1 $\pm$ 4.0 & 16.7 $\pm$ 5.5 \\
RelaxLoss \cite{chen2022relaxloss} & 3.0 $\pm$ 0.2 & 13.4 $\pm$ 0.7 & 19.2 $\pm$ 1.0 & 18.0 $\pm$ 1.7 & 2.5 $\pm$ 1.1 & 13.7 $\pm$ 1.9 & 13.5 $\pm$ 1.1 & 13.8 $\pm$ 2.5 \\
\bottomrule
\end{tabular}
\end{table*}

\subsection{Accuracy-Privacy Trade-off}
\begin{figure*}
    \centering
    \includegraphics[width=0.86\linewidth]{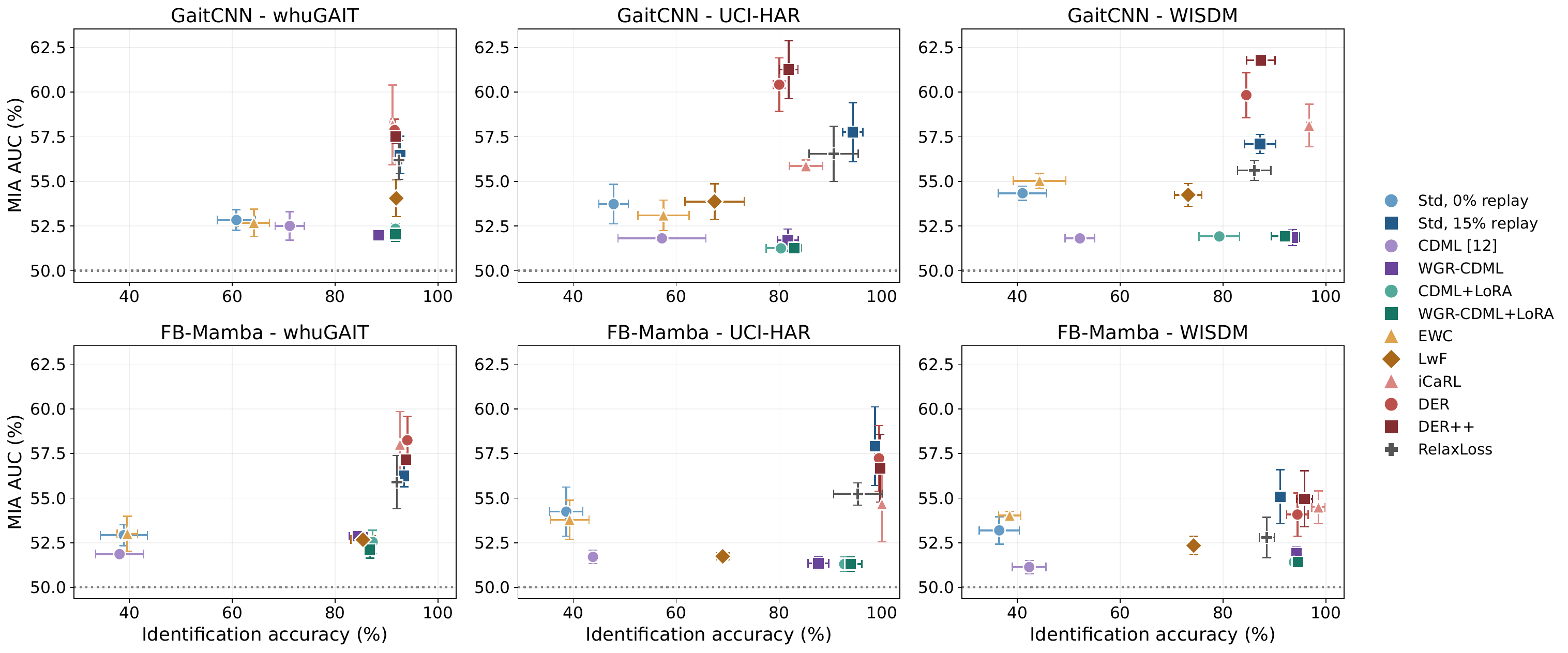}
    \caption{Identification accuracy versus membership inference AUC after the fourth task. CDML-based configurations are evaluated in the \textit{No-key} scenario. Attack AUCs below 0.5 are replaced by (1-AUC) before averaging equally over tasks and attacks within each seed. Points and error bars show the mean and standard deviation over the seeds. The dotted line indicates chance-level performance; higher accuracy and lower attack AUC are preferable.}
    \label{fig:accuracy_privacy}
\end{figure*}

Figure~\ref{fig:accuracy_privacy} pairs the identification accuracy of authorized terminals with the average membership inference AUC.
The CDML-based configurations remain at a direction-corrected AUC of 51.1\%--52.9\%, and adding LoRA or WGR to CDML moves these configurations to higher accuracies without increasing this leakage. In contrast, the baselines that reach a comparable accuracy report a higher attack AUC.

\subsection{Ablation study}
\label{ssec:ablation_results}
Table~\ref{tab:accuracy_ablation} examines identification accuracy with task-specific LoRA adapters fixed.
Adding CDML to LoRA increases mean identification accuracy in five of the six settings, by up to 4.0 percentage points, and WGR improves upon LoRA alone in five of the six settings, by up to 11.8 points (WISDM with GaitCNN).
Table~\ref{tab:mia_ablation} compares the attack results under the four adversaries.
CDML+LoRA and WGR-CDML+LoRA remain at chance in the \textit{No-key} and \textit{Peer-key} scenarios (mean AUC between 49.6\% and 50.6\%), whereas LoRA without CDML reaches up to 54.5\% without adapters, because the shared parameters, trained on the first task, remain exposed.
With the target task's sequence and adapters (\textit{Compromised key}), the leakage rises to at most 55.8\%, comparable to that of LoRA alone, and the \textit{Stolen weights} adversary comes close to this level by recovering the sequence from 64 labeled windows.
The protection therefore depends on keeping both the sequence and the adapters of each task undisclosed.

\begin{table*}[t]
\centering
\caption{Ablation of CDML and WGR with task-specific LoRA adaptation: final task-incremental identification accuracy (\%) after four tasks. Values are mean $\pm$ standard deviation over three seeds. Best results are shown in bold.}
\label{tab:accuracy_ablation}
\begin{tabular}{l ccc ccc}
\toprule
& \multicolumn{3}{c}{GaitCNN} & \multicolumn{3}{c}{FB-Mamba} \\
\cmidrule(lr){2-4} \cmidrule(lr){5-7}
Method & whuGAIT & UCI-HAR & WISDM & whuGAIT & UCI-HAR & WISDM \\
\midrule
LoRA & \textbf{91.8 $\pm$ 0.3} & 76.4 $\pm$ 3.7 & 75.5 $\pm$ 2.3 & 86.6 $\pm$ 1.2 & 89.3 $\pm$ 3.5 & 92.7 $\pm$ 1.5 \\
CDML+LoRA & 91.7 $\pm$ 0.1 & 80.4 $\pm$ 2.9 & 79.3 $\pm$ 4.0 & 87.3 $\pm$ 0.7 & 92.7 $\pm$ 0.5 & 93.8 $\pm$ 0.9 \\
WGR+LoRA & 91.3 $\pm$ 0.4 & 77.5 $\pm$ 4.6 & 87.3 $\pm$ 1.7 & \textbf{87.5 $\pm$ 0.8} & 93.0 $\pm$ 2.2 & \textbf{94.8 $\pm$ 0.9} \\
WGR-CDML+LoRA & 91.7 $\pm$ 0.1 & \textbf{83.0 $\pm$ 1.3} & \textbf{92.1 $\pm$ 2.6} & 86.8 $\pm$ 0.9 & \textbf{93.9 $\pm$ 2.1} & 94.6 $\pm$ 0.7 \\
\bottomrule
\end{tabular}
\end{table*}

\begin{table*}[t]
\centering
\scriptsize
\setlength{\tabcolsep}{3pt}

\caption{Membership inference under the four adversaries of Section~\ref{subsec:threat_model}: mean AUC (\%) / EER (\%) over tasks, seeds and the four shadow-free attacks. For LoRA and WGR+LoRA, which have no key, \textit{No-key}, \textit{Peer-key} and \textit{Stolen weights} denote no adapters, another task's adapters and the target task's adapters, respectively.}
\label{tab:mia_ablation}
\begin{tabular}{ll cccc cccc}
\toprule
& & \multicolumn{4}{c}{GaitCNN} & \multicolumn{4}{c}{FB-Mamba} \\
\cmidrule(lr){3-6} \cmidrule(lr){7-10}
Dataset & Method & No-key & Peer-key & Stolen weights & Comprom. key & No-key & Peer-key & Stolen weights & Comprom. key \\
\midrule
whuGAIT & CDML \cite{milani2026cdml} & 50.9 / 49.1 & 49.6 / 50.3 & 54.3 / 47.1 & 54.1 / 46.9 & 50.3 / 49.3 & 50.4 / 49.7 & 51.7 / 48.2 & 51.0 / 49.4 \\
 & LoRA & 52.2 / 48.8 & 50.8 / 49.5 & 56.0 / 46.7 & -- & 54.5 / 46.6 & 50.9 / 49.3 & 56.4 / 45.4 & -- \\
 & CDML+LoRA & 49.8 / 49.9 & 49.9 / 50.2 & 55.5 / 46.4 & 55.8 / 46.8 & 49.7 / 50.1 & 50.6 / 49.6 & 54.2 / 47.7 & 55.0 / 46.6 \\
 & WGR-CDML & 50.2 / 49.7 & 49.8 / 50.3 & 55.9 / 46.1 & 55.8 / 46.3 & 49.7 / 50.4 & 50.0 / 50.0 & 52.6 / 48.3 & 53.5 / 47.3 \\
 & WGR+LoRA & 52.2 / 48.6 & 51.2 / 49.5 & 56.8 / 45.8 & -- & 52.8 / 48.0 & 51.5 / 49.1 & 54.9 / 46.9 & -- \\
 & WGR-CDML+LoRA & 49.6 / 50.5 & 49.7 / 50.2 & 55.7 / 46.0 & 55.6 / 46.7 & 50.1 / 49.4 & 50.0 / 50.1 & 55.4 / 46.6 & 55.4 / 46.5 \\
\midrule
UCI-HAR & CDML \cite{milani2026cdml} & 50.3 / 49.7 & 50.0 / 49.9 & 52.5 / 48.7 & 52.4 / 48.2 & 49.7 / 50.1 & 49.7 / 50.3 & 52.1 / 48.4 & 51.9 / 48.8 \\
 & LoRA & 50.8 / 49.7 & 50.1 / 50.2 & 51.4 / 49.8 & -- & 51.0 / 49.0 & 49.7 / 50.2 & 53.9 / 46.9 & -- \\
 & CDML+LoRA & 49.8 / 49.6 & 49.7 / 50.4 & 50.8 / 49.7 & 52.0 / 48.8 & 50.4 / 50.0 & 49.7 / 50.4 & 51.5 / 48.7 & 52.7 / 47.5 \\
 & WGR-CDML & 50.2 / 49.9 & 49.7 / 50.3 & 52.5 / 48.7 & 54.1 / 47.5 & 50.0 / 50.1 & 49.8 / 50.1 & 51.1 / 50.0 & 51.3 / 49.4 \\
 & WGR+LoRA & 50.8 / 49.8 & 50.8 / 49.4 & 52.2 / 48.4 & -- & 51.0 / 49.0 & 50.2 / 49.9 & 54.2 / 46.6 & -- \\
 & WGR-CDML+LoRA & 49.8 / 49.8 & 49.7 / 50.4 & 51.4 / 49.6 & 52.8 / 48.3 & 50.4 / 50.0 & 49.9 / 50.2 & 51.7 / 48.6 & 52.9 / 47.6 \\
\midrule
WISDM & CDML \cite{milani2026cdml} & 50.4 / 49.9 & 50.3 / 50.2 & 52.6 / 48.4 & 52.5 / 49.2 & 49.9 / 49.7 & 50.1 / 50.1 & 50.9 / 49.6 & 51.1 / 49.3 \\
 & LoRA & 51.7 / 48.4 & 50.3 / 49.5 & 51.3 / 49.7 & -- & 50.8 / 49.3 & 50.5 / 49.8 & 50.3 / 49.6 & -- \\
 & CDML+LoRA & 49.9 / 50.4 & 50.0 / 50.2 & 51.1 / 48.9 & 52.9 / 48.5 & 49.8 / 50.0 & 50.6 / 49.7 & 50.9 / 49.9 & 51.3 / 49.6 \\
 & WGR-CDML & 50.2 / 49.6 & 50.0 / 50.2 & 52.4 / 48.8 & 53.3 / 47.6 & 49.4 / 50.1 & 50.3 / 49.5 & 52.5 / 48.5 & 52.3 / 49.3 \\
 & WGR+LoRA & 51.8 / 48.5 & 51.0 / 49.1 & 53.3 / 48.3 & -- & 50.8 / 49.3 & 49.8 / 49.9 & 51.1 / 49.5 & -- \\
 & WGR-CDML+LoRA & 49.8 / 50.2 & 49.9 / 50.1 & 50.9 / 49.8 & 52.3 / 49.1 & 49.8 / 50.0 & 50.3 / 49.7 & 50.9 / 49.7 & 51.9 / 49.1 \\
\bottomrule
\end{tabular}
\end{table*}


\subsection{Sequence and Adapter Transmission Costs}
In the proposed framework, the shared backbone is distributed only once during the initial deployment, whereas only task-specific information must be transmitted for each new task.
This information consists of the CDML sequence $s_k$ and the corresponding LoRA adapters.
Since $s_k$ has $n=128$ binary elements, its transmission cost is only 16 bytes per task, regardless of the dataset or backbone architecture.
In contrast, each LoRA adapter consists of a pair of low-rank matrices and requires $r(d_{\mathrm{in}}+d_{\mathrm{out}})$ parameters per adapted layer, where $r$ denotes the LoRA rank and $d_{\mathrm{in}}$ and $d_{\mathrm{out}}$ are the input and output dimensions, respectively.
For the configuration adopted in this work ($r=8$), the total size of the adapters ranges from approximately 43 to 115~KB per task for GaitCNN, and from 9 to 12~KB for FB-Mamba, depending on the number of classes. 
Although the LoRA adapters are several orders of magnitude larger than the 16-byte CDML sequence, they introduce only a modest increase in communication overhead.
As shown in Section~\ref{ssec:acc_results}, this additional cost recovers most of the accuracy loss observed with CDML alone, approaching the accuracy of replay-based baselines without storing or transmitting raw biometric data.

\section{Conclusions}

This paper addresses the problem of mitigating both performance degradation and privacy leakage in continual biometric gait identification. 
The proposed framework combines task-specific Low-Rank Adaptation (LoRA), Wavelet Generative Replay (WGR), and a Code Division Modulation Layer.
By freezing the shared parameters after the initial task, the framework supports adaptation to new identities through lightweight adapters while preserving previously learned task configurations. 
WGR provides a complementary mechanism for incorporating information from earlier tasks without retaining raw biometric windows.

Experiments on three datasets and two backbone architectures show that the combination of CDML and LoRA substantially narrows the accuracy gap with replay-based baselines while maintaining near-chance membership-inference performance when the target task's key and adapters remain undisclosed, even against legitimate holders of another task's key.
Without CDML, the adapters alone leave the shared parameters exposed to an adversary without the key.
At equal attacker access, the proposed configurations leak less than exemplar-based methods such as DER and DER++ and comparably to or less than raw replay and RelaxLoss, without retaining raw biometric samples; the benefit of the proposed configurations lies mainly in restricting access to the task-specific components rather than in reducing what a fully informed adversary can extract.
An adversary who steals a task's adapters and holds labeled windows of the enrolled subjects can, however, recover a functional modulation sequence and approach the leakage of a compromised key, so the adapters must be kept as confidential as the sequence.

Overall, the results support task-specific adaptation and modulation as a practical approach to balancing recognition accuracy, data retention, and privacy in continual biometric systems. 
The observed privacy benefits therefore depend on preserving the confidentiality of both the target task's key and its LoRA adapters.
Future work will investigate secure management and revocation of task-specific secrets, extend the framework to inference without known task identities, and evaluate its scalability and privacy robustness over longer task sequences.


\bibliographystyle{IEEEtran}
\bibliography{references}

@misc{hu2021lora,
      title={{LoRA}: Low-Rank Adaptation of Large Language Models}, 
      author={Edward J. Hu and Yelong Shen and Phillip Wallis and Zeyuan Allen-Zhu and Yuanzhi Li and Shean Wang and Lu Wang and Weizhu Chen},
      year={2021},
      eprint={2106.09685},
      archivePrefix={arXiv},
      primaryClass={cs.CL},
      url={https://arxiv.org/abs/2106.09685}, 
}

@inproceedings{zhao2021continual,
    author    = {Zhao, Bo and Tang, Shixiang and Chen, Dapeng and Bilen, Hakan and Zhao, Rui},
    title     = {Continual Representation Learning for Biometric Identification},
    booktitle = {Proc. of the 2021 IEEE/CVF WACV},
    year      = {2021},
    pages     = {1198-1208}
}

@Article{park2025survey,
    author = {Park, Heon-Sung and Chu, Hyeon-Chang and Sung, Min-Kyung and Kim, Chaewoon and Lee, Jeongwon and Kim, Dae-Won and Lee, Jaesung},
    title = {Survey on Replay-Based Continual Learning and Empirical Validation on Feasibility in Diverse Edge Devices Using a Representative Method},
    journal = {Mathematics},
    volume = {13},
    year = {2025},
    number = {14},
    artiole-number = {2257},
    issn = {2227-7390},
    doi = {10.3390/math13142257}
}

@InProceedings{rebuffi2017icarl,
    author = {Rebuffi, Sylvestre-Alvise and Kolesnikov, Alexander and Sperl, Georg and Lampert, Christoph H.},
    title = {{iCaRL}: Incremental Classifier and Representation Learning},
    booktitle = {Proc. of the IEEE Conference on Computer Vision and Pattern Recognition (CVPR)},
    year = {2017}
}

@article{kirkpatrick2017ewc,
  author = {James Kirkpatrick and Razvan Pascanu and Neil Rabinowitz and Joel Veness  and Guillaume Desjardins  and Andrei A. Rusu  and Kieran Milan  and John Quan  and Tiago Ramalho  and Agnieszka Grabska-Barwinska  and Demis Hassabis  and Claudia Clopath  and Dharshan Kumaran  and Raia Hadsell },
  title = {Overcoming catastrophic forgetting in neural networks},
  journal = {Proc. of the National Academy of Sciences},
  year = {2017},
  volume = {114},
  number = {13},
  pages = {3521-3526},
  doi = {10.1073/pnas.1611835114},
  eprint = {https://www.pnas.org/doi/pdf/10.1073/pnas.1611835114},
}

@InProceedings{camuffo2023continual,
    author    = {Camuffo, Elena and Milani, Simone},
    title     = {Continual Learning for {LiDAR} Semantic Segmentation: Class-Incremental and Coarse-To-Fine Strategies on Sparse Data},
    booktitle = {Proc. of the 2023 IEEE/CVF CVPR Workshops},
    year      = {2023},
}

@inproceedings{lopez2017gradient,
author = {Lopez-Paz, David and Ranzato, Marc'Aurelio},
title = {Gradient episodic memory for continual learning},
year = {2017},
isbn = {9781510860964},
publisher = {Curran Associates Inc.},
address = {Red Hook, NY, USA},
booktitle = {Proc. of NIPS 2017},
pages = {6470–6479},
numpages = {10},
location = {Long Beach, California, USA},
series = {NIPS'17}
}

@inproceedings{perez2018film,
author = {Perez, Ethan and Strub, Florian and de Vries, Harm and Dumoulin, Vincent and Courville, Aaron},
title = {{FiLM}: Visual reasoning with a general conditioning layer},
year = {2018},
isbn = {978-1-57735-800-8},
publisher = {AAAI Press},
booktitle = {Proc. of AAAI 2018},
articleno = {483},
numpages = {10},
location = {New Orleans, Louisiana, USA},
}

@INPROCEEDINGS{shokri2017mia,
  author={Shokri, Reza and Stronati, Marco and Song, Congzheng and Shmatikov, Vitaly},
  booktitle={2017 IEEE Symposium on Security and Privacy (SP)}, 
  title={Membership Inference Attacks Against Machine Learning Models}, 
  year={2017},
  volume={},
  number={},
  pages={3-18},
  doi={10.1109/SP.2017.41}}

@INPROCEEDINGS{yeom2018privacy,
  author={Yeom, Samuel and Giacomelli, Irene and Fredrikson, Matt and Jha, Somesh},
  booktitle={2018 IEEE 31st Computer Security Foundations Symposium (CSF)}, 
  title={Privacy Risk in Machine Learning: Analyzing the Connection to Overfitting}, 
  year={2018},
  volume={},
  number={},
  pages={268-282},
  doi={10.1109/CSF.2018.00027}}

@article{niu2024survey,
title = {A survey on membership inference attacks and defenses in machine learning},
journal = {Journal of Information and Intelligence},
volume = {2},
number = {5},
pages = {404-454},
year = {2024},
issn = {2949-7159},
doi = {https://doi.org/10.1016/j.jiixd.2024.02.001},
author = {Jun Niu and Peng Liu and Xiaoyan Zhu and Kuo Shen and Yuecong Wang and Haotian Chi and Yulong Shen and Xiaohong Jiang and Jianfeng Ma and Yuqing Zhang},
}

@INPROCEEDINGS{carlini2022mia,
  author={Carlini, Nicholas and Chien, Steve and Nasr, Milad and Song, Shuang and Terzis, Andreas and Tramèr, Florian},
  booktitle={2022 IEEE Symposium on Security and Privacy (SP)}, 
  title={Membership Inference Attacks From First Principles}, 
  year={2022},
  volume={},
  number={},
  pages={1897-1914},
  doi={10.1109/SP46214.2022.9833649}}

@INPROCEEDINGS{wei2025online,
  author={Wei, Xiwen and Li, Guihong and Marculescu, Radu},
  booktitle={2025 IEEE/CVF Winter Conference on Applications of Computer Vision (WACV)}, 
  title={Online-{LoRA}: Task-Free Online Continual Learning via Low Rank Adaptation}, 
  year={2025},
  volume={},
  number={},
  pages={6634-6645},
  doi={10.1109/WACV61041.2025.00646}}

@article{bhat2026parameter,
    title={Parameter Efficient Continual Learning with Dynamic Low-Rank Adaptation},
    author={Prashant Shivaram Bhat and Shakib Yazdani and Elahe Arani and Bahram Zonooz},
    journal={Transactions on Machine Learning Research},
    issn={2835-8856},
    year={2026},
    url={https://openreview.net/forum?id=ZqQATq0Geg},
    note={}
}

@inproceedings{milani2026cdml,
    author = {Milani, Simone},
    booktitle={2026 34th European Signal Processing Conference (EUSIPCO)}, 
    title = {Code Division Modulation Layers Against Forgetting and Inference in Continual Gait Identification},
    year = {2026},
    volume={},
    number={},
    pages={},
    doi={},
    url={https://eurasip.org/Proceedings/Eusipco/Eusipco2026/pdfs/0000791.pdf}
}

@ARTICLE{zou2020gaitcnn,
  author={Zou, Qin and Wang, Yanling and Wang, Qian and Zhao, Yi and Li, Qingquan},
  journal={IEEE Trans. Inf. Forensics Secur.},
  title={Deep Learning-Based Gait Recognition Using Smartphones in the Wild},
  year={2020},
  volume={15},
  pages={3197-3212},
  doi={10.1109/TIFS.2020.2985628}
}

@article{wu2026fbmamba,
  author={Wu, Peng and Li, Tianyou and Liu, Hangkai and Zhong, Haoran and Ding, Ziyun and Li, Yibin and Song, Rui and Zhang, Huanghe},
  title={{FB-Mamba}, an Efficient Bidirectional State Space Model for Wearable Sensor-Based Gait Analysis},
  journal={Research Square},
  year={2026},
  doi={10.21203/rs.3.rs-8933284/v1},
  note={Preprint, not yet peer-reviewed}
}

@misc{gu2023mamba,
    title={Mamba: Linear-Time Sequence Modeling with Selective State Spaces}, 
    author={Albert Gu and Tri Dao},
    year={2023},
    eprint={2312.00752},
    archivePrefix={arXiv},
    primaryClass={cs.LG},
    url={https://arxiv.org/abs/2312.00752}, 
}

@InProceedings{farajtabar2020orthogonal,
    title = 	 {Orthogonal Gradient Descent for Continual Learning},
    author =       {Farajtabar, Mehrdad and Azizan, Navid and Mott, Alex and Li, Ang},
    booktitle = 	 {Proc. of the Twenty Third International Conference on Artificial Intelligence and Statistics},
    pages = 	 {3762--3773},
    year = 	 {2020},
    editor = 	 {Chiappa, Silvia and Calandra, Roberto},
    volume = 	 {108},
    month = 	 {Aug},
    publisher =    {PMLR},
    url = 	 {https://proceedings.mlr.press/v108/farajtabar20a.html},
}

@misc{saha2021gradient,
    title={Gradient Projection Memory for Continual Learning}, 
    author={Saha, Gobinda and Garg, Isha and Roy, Kaushik},
    year={2021},
    eprint={2103.09762},
    archivePrefix={arXiv},
    primaryClass={cs.LG},
    url={https://arxiv.org/abs/2103.09762}, 
}

@inproceedings{ucihar2013,
    author = {Anguita, Davide and Ghio, Alessandro and Oneto, Luca and Parra, Xavier and Reyes-Ortiz, Jorge L.},
    title = {A Public Domain Dataset for Human Activity Recognition Using Smartphones},
    booktitle = {Proc. of 2013 ESANN},
    year = {2013},
    address = {Bruges, Belgium},
    pages = {437-442},
    isbn = {978-2-87419-081-0}
}

@ARTICLE{weiss2019wisdm,
  author={Weiss, Gary M. and Yoneda, Kenichi and Hayajneh, Thaier},
  journal={IEEE Access}, 
  title={Smartphone and Smartwatch-Based Biometrics Using Activities of Daily Living}, 
  year={2019},
  volume={7},
  number={},
  pages={133190-133202},
  doi={10.1109/ACCESS.2019.2940729}
  }

@INPROCEEDINGS{zhu2021prototype,
  author={Zhu, Fei and Zhang, Xu-Yao and Wang, Chuang and Yin, Fei and Liu, Cheng-Lin},
  booktitle={Proc. of 2021 IEEE/CVF CVPR}, 
  title={Prototype Augmentation and Self-Supervision for Incremental Learning}, 
  year={2021},
  volume={},
  number={},
  pages={5867-5876},
  doi={10.1109/CVPR46437.2021.00581}
  }

@INPROCEEDINGS{delange2021continual,
  author={De Lange, Matthias and Tuytelaars, Tinne},
  booktitle={2021 IEEE/CVF International Conference on Computer Vision (ICCV)}, 
  title={Continual Prototype Evolution: Learning Online from Non-Stationary Data Streams}, 
  year={2021},
  volume={},
  number={},
  pages={8230-8239},
  doi={10.1109/ICCV48922.2021.00814}}

@book{viterbi1995cdma,
  author    = {Viterbi, Andrew J.},
  title     = {CDMA: Principles of Spread Spectrum Communication},
  series    = {Addison-Wesley Wireless Communications Series},
  publisher = {Addison-Wesley},
  address   = {Reading, MA, USA},
  year      = {1995},
  isbn      = {978-0-201-63374-0}
}

@misc{li2017lwf,
      title={Learning without Forgetting}, 
      author={Zhizhong Li and Derek Hoiem},
      year={2017},
      eprint={1606.09282},
      archivePrefix={arXiv},
      primaryClass={cs.CV},
      url={https://arxiv.org/abs/1606.09282}, 
}

@inproceedings{buzzega2020der,
 author = {Buzzega, Pietro and Boschini, Matteo and Porrello, Angelo and Abati, Davide and Calderara, Simone},
 booktitle = {Advances in Neural Information Processing Systems},
 editor = {H. Larochelle and M. Ranzato and R. Hadsell and M.F. Balcan and H. Lin},
 pages = {15920--15930},
 publisher = {Curran Associates, Inc.},
 title = {Dark Experience for General Continual Learning: a Strong, Simple Baseline},
 volume = {33},
 year = {2020}
}

@InProceedings{choquette2021label,
  title = 	 {Label-Only Membership Inference Attacks},
  author =       {Choquette-Choo, Christopher A. and Tramer, Florian and Carlini, Nicholas and Papernot, Nicolas},
  booktitle = 	 {Proceedings of the 38th International Conference on Machine Learning},
  pages = 	 {1964--1974},
  year = 	 {2021},
  editor = 	 {Meila, Marina and Zhang, Tong},
  volume = 	 {139},
  series = 	 {Proceedings of Machine Learning Research},
  month = 	 {18--24 Jul},
  publisher =    {PMLR},
}

@misc{song2020systematic,
      title={Systematic Evaluation of Privacy Risks of Machine Learning Models}, 
      author={Liwei Song and Prateek Mittal},
      year={2020},
      eprint={2003.10595},
      archivePrefix={arXiv},
      primaryClass={cs.CR},
      url={https://arxiv.org/abs/2003.10595}, 
}

@article{kerckhoffs1883,
    author  = {Kerckhoffs, Auguste},
    title   = {La cryptographie militaire},
    journal = {Journal des sciences militaires},
    volume  = {IX},
    pages   = {5--38},
    year    = {1883}
}

@inproceedings{krawczyk2010hkdf,
  author    = {Krawczyk, Hugo},
  title     = {Cryptographic Extraction and Key Derivation: The {HKDF} Scheme},
  booktitle = {Advances in Cryptology -- CRYPTO 2010},
  series    = {Lecture Notes in Computer Science},
  volume    = {6223},
  pages     = {631--648},
  publisher = {Springer},
  year      = {2010}
}

@inproceedings{chen2022relaxloss,
  author    = {Chen, Dingfan and Yu, Ning and Fritz, Mario},
  title     = {{RelaxLoss}: Defending Membership Inference Attacks without Losing Utility},
  booktitle = {International Conference on Learning Representations (ICLR)},
  year      = {2022}
}

@inproceedings{abadi2016dpsgd,
  author    = {Abadi, Mart{\'\i}n and Chu, Andy and Goodfellow, Ian and McMahan, H. Brendan and Mironov, Ilya and Talwar, Kunal and Zhang, Li},
  title     = {Deep Learning with Differential Privacy},
  booktitle = {Proc. ACM SIGSAC Conf. Computer and Communications Security (CCS)},
  pages     = {308--318},
  year      = {2016}
}

@inproceedings{nasr2018advreg,
  author    = {Nasr, Milad and Shokri, Reza and Houmansadr, Amir},
  title     = {Machine Learning with Membership Privacy using Adversarial Regularization},
  booktitle = {Proc. ACM SIGSAC Conf. Computer and Communications Security (CCS)},
  pages     = {634--646},
  year      = {2018}
}

@inproceedings{jia2019memguard,
  author    = {Jia, Jinyuan and Salem, Ahmed and Backes, Michael and Zhang, Yang and Gong, Neil Zhenqiang},
  title     = {{MemGuard}: Defending against Black-Box Membership Inference Attacks via Adversarial Examples},
  booktitle = {Proc. ACM SIGSAC Conf. Computer and Communications Security (CCS)},
  pages     = {259--274},
  year      = {2019}
}

@inproceedings{tang2022selena,
  author    = {Tang, Xinyu and Mahloujifar, Saeed and Song, Liwei and Shejwalkar, Virat and Nasr, Milad and Houmansadr, Amir and Mittal, Prateek},
  title     = {Mitigating Membership Inference Attacks by Self-Distillation Through a Novel Ensemble Architecture},
  booktitle = {Proc. USENIX Security Symposium},
  pages     = {1433--1450},
  year      = {2022}
}

@article{jha2021continual,
    title = {Continual learning in sensor-based human activity recognition: An empirical benchmark analysis},
    journal = {Information Sciences},
    volume = {575},
    pages = {1-21},
    year = {2021},
    issn = {0020-0255},
    doi = {https://doi.org/10.1016/j.ins.2021.04.062},
    author = {Saurav Jha and Martin Schiemer and Franco Zambonelli and Juan Ye},
}

@INPROCEEDINGS{liu2023selfsupervised,
    author = {Liu, Jason and Deldari, Shohreh and Xue, Hao and Nguyen, Van and Salim, Flora D.},
    booktitle = {2023 24th IEEE International Conference on Mobile Data Management (MDM)},
    title = {{Self-supervised Activity Representation Learning with Incremental Data: An Empirical Study}},
    year = {2023},
    volume = {},
    ISSN = {},
    pages = {39-44},
    doi = {10.1109/MDM58254.2023.00019},
    publisher = {IEEE Computer Society},
    address = {Los Alamitos, CA, USA},
    month = {7}
}

\vfill

\end{document}